\documentclass[journal]{new-aiaa}
\usepackage[utf8]{inputenc}
\usepackage{textcomp}
\usepackage{graphicx}
\usepackage{amsmath}
\allowdisplaybreaks
\usepackage{longtable,tabularx}
\usepackage{epstopdf}
\providecommand{\bm}[1]{\boldsymbol{#1}}
\newcommand{\sun}{\odot}

\title{Mean Dynamics of Nonsingular Relative Orbital Elements Under Solar Radiation Pressure and Earth Shadow}

\author{Ahmed Mahfouz\footnote{GNC Engineer}}
\affil{ClearSpace Today SA, Luxembourg, Luxembourg}

\begin{document}

\maketitle

\section*{Nomenclature}

{\renewcommand\arraystretch{1.0}
\noindent\begin{longtable*}{@{}l @{\quad=\quad} l@{}}
$a,\ n$ & semimajor axis, m, and mean motion, rad/s \\
$a,L,h,k,p,q$ & equinoctial elements, Eq.~\eqref{eq:equinoctial} \\
$\bm{B}$ & influence matrix of the radial, transverse, normal (RTN) acceleration on the element rates \\
$C,\ \Gamma$ & SRP rate scale $u_{\mathrm{srp}}/(an)$, rad/s, and short-period scale $u_{\mathrm{srp}}/(an^2)$ \\
$\bm{u}_1$ & short-period correction, osculating minus mean elements \\
$u_{\mathrm{srp}}$ & magnitude of the solar radiation pressure (SRP) acceleration, m/s$^2$ \\
$\alpha_\sun,\ \delta_\sun$ & right ascension and declination of the Sun, rad \\
$\bm{\alpha},\ \delta\bm{\alpha}$ & equinoctial elements and nonsingular relative orbital elements (NSROE) \\
$\varepsilon$ & half-angle of the shadow arc, rad \\
$\kappa$ & reduction factor of the eccentricity-vector drift by the shadow \\
$\mu,\ R_E$ & gravitational parameter, m$^3$/s$^2$, and equatorial radius, m, of the Earth \\
$\nu$ & shadow function, 1 in sunlight, 0 in the shadow \\
$\psi$ & longitude relative to the Sun, $L-\alpha_\sun$, rad \\
$\Delta(\cdot)$ & servicer minus target value \\
$\langle\cdot\rangle$ & average over one revolution of $L$ \\
\multicolumn{2}{@{}l}{Subscripts and accents}\\
$s,\ t$ & servicer, target \\
osc & osculating value \\
$\bar{(\cdot)}$ & mean value \\
\end{longtable*}}

\addtocounter{table}{-1}

\section{Introduction}

\lettrine{O}{n-orbit} servicing of spacecraft has been an active field of research and development for several decades \cite{li2019OnOrbit}, and it has recently reached commercial operation in geostationary orbit (GEO). The two Mission Extension Vehicles docked with Intelsat~901 in 2020 and with Intelsat~10-02 in 2021 \cite{pyrak2022Performance}. In such missions, the servicer rendezvouses with its client and holds a sequence of relative positions for days or weeks. Its guidance and relative navigation systems therefore require a compact yet accurate model of the relative motion in the GEO environment.

In GEO, the dominant differential perturbation acting on a close formation is solar radiation pressure (SRP), driven by the different area-to-mass ratios of the servicer and its client \cite{guffanti2019Linear,spiridonova2016Formation,costantini2025Perturbed}. Over one day, the differential SRP shifts the relative eccentricity vector by hundreds of meters. It also drives a once-per-orbit oscillation of the relative position with an amplitude of up to about a hundred meters (see Sec.~\ref{sec:validation}). Furthermore, around the two equinoxes of each year, both spacecraft cross the Earth shadow once per orbit for up to about 70~min, and SRP vanishes during these passages (see Sec.~\ref{sec:shadow}).

Relative motion models based on relative orbital elements (ROE) propagate the mean relative state by means of state transition matrices (STMs) \cite{sullivan2017Comprehensive,koenig2017New}, which are commonly utilized by guidance schemes to plan formation maneuvers \cite{mahfouz2025Fuel,mahfouz2025DeltaV}. Since GEO orbits are near circular and near equatorial, the singular and quasi-nonsingular ROE are undefined there. In contrast, the set of nonsingular ROE (NSROE) introduced by Koenig et al. remains well defined, as they are built on the equinoctial elements \cite{koenig2017New,broucke1972Equinoctial}. It is worth noting that the STMs propagate mean elements, whereas the measurements and the control act on the osculating state. The mapping between the two is known as the mean--osculating transformation. For the Earth oblateness, this transformation is applied to the absolute elements of each spacecraft, since the perturbation is accurately known \cite{brouwer1959Solution,schaub2003Analytical,gaias2020Analytical}. For SRP, however, the absolute acceleration of each spacecraft is poorly known, while their difference is precisely the quantity that a relative navigation filter estimates.

The first-order SRP perturbations of a single orbit in the presence of the Earth shadow have been studied extensively. Integrating the Gauss variational equations over the sunlit arc yields the short-period terms in sunlight and the net change of the elements per revolution, where the ends of the arc are computed numerically \cite{kozai1961Effects,aksnes1976Short}. The shadow was also included in analytical and semi-analytical long-term theories \cite{ferrazmello1972Analytical,hubaux2013Impact}. These works, however, address the absolute motion of a single object. Relative motion models that account for SRP either neglect the eclipses \cite{costantini2025Perturbed}, scale the differential SRP acceleration by a shadow function \cite{spiridonova2016Formation}, or absorb the effect of the eclipses in an empirically estimated drift of the relative semimajor axis \cite{guffanti2019Linear}. To the author's knowledge, neither a closed-form mean relative motion model nor a continuous mean--osculating transformation of nonsingular ROE that accounts for the Earth shadow is available in the literature.

In this Note, the Earth shadow is brought into the mean relative motion. To this end, the sunlit-arc averaging of Refs.~\cite{kozai1961Effects,aksnes1976Short} is specialized to near-circular, near-equatorial orbits and written in equinoctial elements, where the shadow arc is obtained in closed form from the Sun declination. Working to first order in SRP and adopting a cylindrical shadow model, the contributions of this Note are as follows:
\begin{itemize}
\item Derivation of the mean dynamics of the NSROE in the presence of the Earth shadow, in the form of an STM augmented with the differential SRP acceleration;
\item Development of a zero-average mean--osculating transformation of the NSROE that is valid both in sunlight and in the shadow and is continuous at the shadow entry and exit;
\item Validation of the proposed model against a numerical propagation through a full GEO eclipse season, which also quantifies the error committed when the shadow is omitted.
\end{itemize}
It is to be emphasized that both the STM and the transformation depend on the SRP properties only through the differential acceleration, which can be estimated by a relative navigation filter.

The remainder of this Note is organized as follows. Section~\ref{sec:elements} introduces the adopted elements, the assumptions, and the SRP rates. Section~\ref{sec:averaging} presents the first-order averaging without shadow, and Section~\ref{sec:shadow} extends it to account for the Earth shadow. The mean dynamics of the NSROE are derived in Section~\ref{sec:nsroe} and validated numerically in Section~\ref{sec:validation}. Finally, Section~\ref{sec:conclusions} concludes the Note.

\section{Elements, Assumptions, and SRP Rates}
\label{sec:elements}

The equinoctial elements are adopted in this Note to describe the absolute orbits, as they remain nonsingular for circular and equatorial orbits. They are defined as follows \cite{broucke1972Equinoctial}:
\begin{equation}
\bm{\alpha} = [a,\ L,\ h,\ k,\ p,\ q]^T,\quad
L = \Omega+\omega+M,\quad
\begin{bmatrix} h\\ k\end{bmatrix} = e\begin{bmatrix}\cos(\omega+\Omega)\\ \sin(\omega+\Omega)\end{bmatrix},\quad
\begin{bmatrix} p\\ q\end{bmatrix} = \tan\frac{i}{2}\begin{bmatrix}\cos\Omega\\ \sin\Omega\end{bmatrix},
\label{eq:equinoctial}
\end{equation}
where $e$, $i$, $\Omega$, $\omega$, and $M$ are the eccentricity, the inclination, the right ascension of the ascending node, the argument of perigee, and the mean anomaly, respectively, and $L$ is the mean longitude. Note that the labels of $h$ and $k$, as well as those of $p$ and $q$, are interchanged with respect to Ref.~\cite{broucke1972Equinoctial} in order to follow the component order of the NSROE \cite{koenig2017New}. For a servicer $s$ flying relative to a target $t$, the NSROE are defined according to \cite{koenig2017New}
\begin{equation}
\delta\bm{\alpha} = \left[\frac{a_s-a_t}{a_t},\ L_s-L_t,\ h_s-h_t,\ k_s-k_t,\ p_s-p_t,\ q_s-q_t\right]^T \triangleq [\delta a,\ \delta L,\ \delta h,\ \delta k,\ \delta p,\ \delta q]^T,
\label{eq:nsroe}
\end{equation}
where $a_t\,\delta\bm{\alpha}$ (in meters) are referred to as the dimensional NSROE.

The following assumptions are adopted throughout this Note:
\begin{enumerate}
\renewcommand{\labelenumi}{\arabic{enumi})}
\item The orbits are near circular and near equatorial ($e\ll 1$ and $i\ll 1$), as is the case for GEO spacecraft;
\item SRP is modeled as a cannon-ball acceleration, $u_{\mathrm{srp}} = P_\sun C_R A/m$, where $P_\sun$ is the solar radiation pressure at 1 AU, $C_R$ is the reflectivity coefficient, $A$ is the cross-section, and $m$ is the mass. This acceleration is scaled by the inverse square of the slowly varying Sun distance (in astronomical units);
\item The Sun direction, defined by its right ascension $\alpha_\sun$ and declination $\delta_\sun$, is constant over one revolution, so that $L$ is the only fast angle;
\item The perturbation is treated to first order in $u_{\mathrm{srp}}$.
\end{enumerate}

Under assumption 1, the Gauss variational equations expressed in equinoctial elements \cite{battin1999Introduction} map an acceleration $\bm{f} = [f_R,\ f_T,\ f_N]^T$ in the radial, transverse, normal (RTN) frame to the element rates by means of the influence matrix
\begin{equation}
\bm{B}(L) = \frac{1}{an}
\begin{bmatrix}
0 & 2a & 0\\
-2 & 0 & 0\\
\sin L & 2\cos L & 0\\
-\cos L & 2\sin L & 0\\
0 & 0 & \tfrac{1}{2}\cos L\\
0 & 0 & \tfrac{1}{2}\sin L
\end{bmatrix},
\label{eq:B}
\end{equation}
in which the true longitude is replaced by $L$, since the two differ only by terms of order $e$. The SRP acceleration points away from the Sun and is written in the RTN frame as $\bm{f} = -u_{\mathrm{srp}}\,[\cos\delta_\sun\cos\psi,\ -\cos\delta_\sun\sin\psi,\ \sin\delta_\sun]^T$, where $\psi\triangleq L-\alpha_\sun$ is the longitude relative to the Sun. Letting $C \triangleq u_{\mathrm{srp}}/(an)$, the SRP rates ($\dot{\bm{\alpha}}_{\mathrm{srp}} = \bm{B}\bm{f}$) are obtained as follows:
\begin{equation}
\dot{\bm{\alpha}}_{\mathrm{srp}} = C
\begin{bmatrix}
2a\cos\delta_\sun\sin\psi\\
2\cos\delta_\sun\cos\psi\\
-\tfrac{3}{2}\cos\delta_\sun\sin\alpha_\sun + \tfrac{1}{2}\cos\delta_\sun\sin(2L-\alpha_\sun)\\
\tfrac{3}{2}\cos\delta_\sun\cos\alpha_\sun - \tfrac{1}{2}\cos\delta_\sun\cos(2L-\alpha_\sun)\\
-\tfrac{1}{2}\sin\delta_\sun\cos L\\
-\tfrac{1}{2}\sin\delta_\sun\sin L
\end{bmatrix}.
\label{eq:srprates}
\end{equation}

\section{First-Order Averaging Without Shadow}
\label{sec:averaging}

Following the first-order averaging approach of Ref.~\cite{ely2015Transforming}, the osculating elements are written as the sum of the mean elements and a short-period correction $\bm{u}_1$, which is periodic in $L$ and has a zero average over one revolution:
\begin{equation}
\bm{\alpha}_{\mathrm{osc}} = \bar{\bm{\alpha}} + \bm{u}_1(\bar{\bm{\alpha}}, L) + O(u_{\mathrm{srp}}^2).
\label{eq:nearidentity}
\end{equation}
The first-order perturbation $\bm{f}_1$ consists of the SRP rates and a Keplerian term, as follows:
\begin{equation}
\bm{f}_1 = \dot{\bm{\alpha}}_{\mathrm{srp}} + \dot{\bm{\alpha}}_{\mathrm{kep}},
\label{eq:f1}
\end{equation}
where $\dot{\bm{\alpha}}_{\mathrm{kep}}$ is the change of the Keplerian rate of $L$ due to the semimajor-axis correction $u_{1,a}$. Since the osculating mean motion is $n(\bar a + u_{1,a}) = n(\bar a) - \tfrac{3}{2}(n/\bar a)\,u_{1,a}$ to first order, this term can be written as
\begin{equation}
\dot{\bm{\alpha}}_{\mathrm{kep}} = -\frac{3n}{2\bar a}\,u_{1,a}\,[0,\ 1,\ 0,\ 0,\ 0,\ 0]^T .
\label{eq:kep}
\end{equation}
The mean rates are given by the average of the first-order perturbation $\bm{f}_1$ over one revolution ($\langle\bm{f}_1\rangle = \frac{1}{2\pi}\int_0^{2\pi}\bm{f}_1\,dL$), while $\bm{u}_1$ is obtained by solving \cite{ely2015Transforming}
\begin{equation}
n\,\frac{\partial\bm{u}_1}{\partial L} = \bm{f}_1 - \langle\bm{f}_1\rangle .
\label{eq:homological}
\end{equation}
Since $u_{1,a}$ has a zero average, $\langle\dot{\bm{\alpha}}_{\mathrm{kep}}\rangle = \bm{0}$, and the Keplerian term only contributes to the correction of $L$. The mean rates therefore reduce to $\langle\bm{f}_1\rangle = \langle\dot{\bm{\alpha}}_{\mathrm{srp}}\rangle$, which follow from averaging Eq.~\eqref{eq:srprates}:
\begin{equation}
\langle\dot{\bm{\alpha}}_{\mathrm{srp}}\rangle = \tfrac{3}{2}\,C\cos\delta_\sun\,[0,\ 0,\ -\sin\alpha_\sun,\ \cos\alpha_\sun,\ 0,\ 0]^T .
\label{eq:meanrates}
\end{equation}
Hence, SRP drives only the eccentricity vector, in the direction perpendicular to the Sun direction. This is in line with the behavior of the relative eccentricity vector reported in Ref.~\cite{guffanti2019Linear}. Integrating Eq.~\eqref{eq:homological} with $\Gamma\triangleq C/n = u_{\mathrm{srp}}/(an^2)$ yields the short-period correction
\begin{equation}
\bm{u}_1 = \Gamma
\begin{bmatrix}
-2a\cos\delta_\sun\cos\psi\\
5\cos\delta_\sun\sin\psi\\
-\tfrac{1}{4}\cos\delta_\sun\cos(2L-\alpha_\sun)\\
-\tfrac{1}{4}\cos\delta_\sun\sin(2L-\alpha_\sun)\\
-\tfrac{1}{2}\sin\delta_\sun\sin L\\
\tfrac{1}{2}\sin\delta_\sun\cos L
\end{bmatrix}.
\label{eq:u1}
\end{equation}
Consequently, the mean-to-osculating map is $\bm{\alpha}_{\mathrm{osc}} = \bar{\bm{\alpha}} + \bm{u}_1(\bar L)$, while the osculating-to-mean map is $\bar{\bm{\alpha}} = \bm{\alpha}_{\mathrm{osc}} - \bm{u}_1(L_{\mathrm{osc}})$. Evaluating $\bm{u}_1$ at $L_{\mathrm{osc}}$ instead of $\bar L$ is justified, as it changes the result only at second order.

\section{Earth Shadow}
\label{sec:shadow}

\subsection{Shadow Arc}

In this Note, the Earth shadow is modeled as a cylinder of radius $R_E$ \cite{hubaux2013Influence}, neglecting the penumbra. This simplification is justified, since the illumination across the penumbra of the conical model \cite{montenbruck2000Satellite} is nearly symmetric about the cylinder edge, where about half of the solar disk is hidden. Indeed, although each crossing of the penumbra lasts about 2~min at the GEO equinox, the equivalent arc over which SRP is lost, $\int(1-\nu)\,dL$, amounts to 17.404~deg for the conical model and to 17.401~deg for the cylinder, a difference of only 0.02\%. Accordingly, the perturbation becomes $\nu\,\dot{\bm{\alpha}}_{\mathrm{srp}}$, where $\nu$ is the shadow function \cite{montenbruck2000Satellite} (1 in sunlight and 0 in the shadow). The spacecraft, located at a distance $a$ along the radial unit vector $\hat{\bm{r}}$, is in the shadow when it is on the night side of the Earth and within a distance $R_E$ from the Sun line. Letting $\hat{\bm{s}}$ be the unit vector pointing to the Sun and $\rho\triangleq R_E/a$, this condition can be written as
\begin{equation}
\hat{\bm{r}}\cdot\hat{\bm{s}} = \cos\delta_\sun\cos\psi < -\sqrt{1-\rho^2}
\quad\Longleftrightarrow\quad
\psi\in[\pi-\varepsilon,\ \pi+\varepsilon],\qquad
\cos\varepsilon = \frac{\sqrt{1-\rho^2}}{\cos\delta_\sun}.
\label{eq:epsilon}
\end{equation}
Notably, the shadow arc exists only during the eclipse seasons ($|\delta_\sun| < \arcsin\rho$). The spacecraft enters the shadow at $\psi_{\mathrm{in}} = \pi-\varepsilon$ and exits it at $\psi_{\mathrm{out}} = \pi+\varepsilon$. In GEO, $\rho = 0.1513$, which results in eclipse seasons of about three weeks on each side of the equinoxes. At the equinox, $\varepsilon = 8.70$~deg, and the shadow spans 4.8\% of the orbit (69~min). It is important to note that Eq.~\eqref{eq:epsilon} neglects the terms of order $i$ in $\hat{\bm{r}}\cdot\hat{\bm{s}}$. For an inclined orbit, as is often the case for defunct GEO spacecraft, $\delta_\sun$ is to be replaced by the elevation of the Sun above the orbital plane, while the SRP rates of Eq.~\eqref{eq:srprates} require additional terms in $i$, which is beyond the scope of this Note.

\subsection{Mean Rates}

The effect of the shadow on the mean rates is obtained by removing from Eq.~\eqref{eq:meanrates} the integral of Eq.~\eqref{eq:srprates} over the shadow arc:
\begin{equation}
\Delta\bm{m} \triangleq \frac{1}{2\pi}\int_{\pi-\varepsilon}^{\pi+\varepsilon}\dot{\bm{\alpha}}_{\mathrm{srp}}\,d\psi
= \frac{C}{2\pi}
\begin{bmatrix}
0\\
-4\cos\delta_\sun\sin\varepsilon\\
\cos\delta_\sun\sin\alpha_\sun\left(\tfrac{1}{2}\sin 2\varepsilon - 3\varepsilon\right)\\
\cos\delta_\sun\cos\alpha_\sun\left(3\varepsilon - \tfrac{1}{2}\sin 2\varepsilon\right)\\
\sin\delta_\sun\cos\alpha_\sun\sin\varepsilon\\
\sin\delta_\sun\sin\alpha_\sun\sin\varepsilon
\end{bmatrix}.
\label{eq:dm}
\end{equation}
Consequently, the mean SRP rates in the presence of the shadow are
\begin{equation}
\langle\nu\,\dot{\bm{\alpha}}_{\mathrm{srp}}\rangle = \langle\dot{\bm{\alpha}}_{\mathrm{srp}}\rangle - \Delta\bm{m} =
C\begin{bmatrix}
0\\
\tfrac{2}{\pi}\cos\delta_\sun\sin\varepsilon\\
-\tfrac{3}{2}\kappa\cos\delta_\sun\sin\alpha_\sun\\
\tfrac{3}{2}\kappa\cos\delta_\sun\cos\alpha_\sun\\
-\tfrac{1}{2\pi}\sin\delta_\sun\cos\alpha_\sun\sin\varepsilon\\
-\tfrac{1}{2\pi}\sin\delta_\sun\sin\alpha_\sun\sin\varepsilon
\end{bmatrix},
\qquad
\kappa \triangleq 1 - \frac{\varepsilon}{\pi} + \frac{\sin 2\varepsilon}{6\pi}.
\label{eq:meanrates_shadow}
\end{equation}
These rates are the sunlit-arc integrals of Refs.~\cite{kozai1961Effects,aksnes1976Short}, written in equinoctial elements for a near-circular, near-equatorial orbit, where the ends of the arc are obtained in closed form. Since the shadow is symmetric about the anti-Sun direction, the drift of the eccentricity vector keeps its direction and is only reduced by the factor $\kappa$ (0.968 at the GEO equinox). The semimajor axis, in turn, still exhibits no drift. Indeed, the net change of $a$ per revolution follows from the work of SRP over the sunlit arc, which vanishes since the shadow entry and exit lie at the same distance from the Sun line. On an eccentric orbit, however, the entry and exit radii differ, and $a$ drifts at a rate of order $e\,u_{\mathrm{srp}}/n$, which is neglected under assumption 1. This drift is proportional to the component of the eccentricity vector perpendicular to the Sun direction. It therefore remains negligible for GEO spacecraft controlled by the sun-pointing perigee strategy \cite{soop1994Handbook}, which keeps the eccentricity vector aligned with the Sun direction. Nonetheless, it may contribute to the empirical drift of the relative semimajor axis estimated in Ref.~\cite{guffanti2019Linear}. Additionally, two new drifts appear. The first is a drift of $L$, since the shadow removes the arc where the radial SRP component (which drives $L$) is largest. The second is a drift of $(p,q)$, which remains small since $|\sin\delta_\sun| < \rho$.

\subsection{Short-Period Correction}

To obtain the short-period correction in the presence of the shadow, Eq.~\eqref{eq:homological} is integrated over one revolution starting at the shadow exit, with $\bm{f}_1 = \nu\,\dot{\bm{\alpha}}_{\mathrm{srp}} - \tfrac{3}{2}(n/\bar a)\,u_{1,a}\hat{\bm{e}}_L$, where $\hat{\bm{e}}_L$ selects the $L$ component. Let $\varphi = (\psi-\psi_{\mathrm{out}}) \bmod 2\pi$ be the angle traveled since the exit, such that the spacecraft is in sunlight for $\varphi < 2\pi-2\varepsilon$. The correction can then be split into an SRP part and the Keplerian coupling as $\bm{u}_1 = \bm{s} + \ell\,\hat{\bm{e}}_L$. Letting $\bm{s}^{(0)}$ denote the SRP part without shadow (Eq.~\eqref{eq:u1} with 2 instead of 5 in the $L$ component), the two parts are given by
\begin{equation}
\bm{s} =
\begin{cases}
\bm{s}^{(0)}(L) + \dfrac{\varphi}{n}\,\Delta\bm{m} + \bm{c}, & \text{sunlight},\\[3mm]
\bm{s}^{(0)}(\alpha_\sun+\psi_{\mathrm{in}}) + \dfrac{2\pi-2\varepsilon}{n}\,\Delta\bm{m} - \dfrac{\varphi-2\pi+2\varepsilon}{n}\,\langle\nu\,\dot{\bm{\alpha}}_{\mathrm{srp}}\rangle + \bm{c}, & \text{shadow},
\end{cases}
\label{eq:s}
\end{equation}
\begin{equation}
\ell =
\begin{cases}
\chi\,(\sin\psi+\sin\varepsilon) - \varphi\,\beta + c_\ell, & \text{sunlight},\\
2\chi\sin\varepsilon - (2\pi-2\varepsilon)\,\beta - (\varphi-2\pi+2\varepsilon)(\chi\cos\varepsilon+\beta) + c_\ell, & \text{shadow},
\end{cases}
\label{eq:ell}
\end{equation}
where $\chi\triangleq 3\Gamma\cos\delta_\sun$. The constants $\beta$, $c_\ell$, and $\bm{c}$ ensure that $\bm{u}_1$ has a zero average and are listed in the Appendix.

In sunlight, the SRP part equals the correction without shadow plus a ramp, since the subtracted average is smaller by $\Delta\bm{m}$. In the shadow, in contrast, the ramp of $\bm{s}$ cancels the mean drift and $u_{1,a}$ is frozen. In other words, the osculating elements remain constant except for $L$, which advances at the Keplerian rate of the osculating $a$, as expected in the absence of any force \cite{aksnes1976Short}. It is to be emphasized that $\bm{u}_1$ is offset by $\bm{c}$ and $c_\ell$ to a zero average, unlike the perturbations counted from the shadow exit in Ref.~\cite{aksnes1976Short}. It therefore defines mean elements whose rates are given by Eq.~\eqref{eq:meanrates_shadow}. Furthermore, both branches join at the shadow entry and exit, and the mean state hence requires no reset at either of them. Finally, Eqs.~\eqref{eq:s}--\eqref{eq:ell} reduce to Eq.~\eqref{eq:u1} in the absence of shadow ($\varepsilon = 0$).

\section{Mean Dynamics of the NSROE}
\label{sec:nsroe}

For a close formation, $L_s\approx L_t$ and $a_s\approx a_t \triangleq a$. Consequently, both spacecraft share $\psi$, $\varepsilon$, $n$, and the harmonics of Eqs.~\eqref{eq:u1}--\eqref{eq:ell} (evaluated at the target longitude $L_t$). By differencing the absolute results and normalizing $\delta a$ by $a$, only the SRP magnitudes differ, and the mean--osculating transformation of the NSROE can be written as
\begin{equation}
\delta\bm{\alpha}_{\mathrm{osc}} = \delta\bar{\bm{\alpha}} + \mathrm{diag}(1/a,1,1,1,1,1)\,\bm{u}_1\big|_{\Gamma\to\Delta\Gamma,\ L\to L_t},
\qquad
\Delta\Gamma = \frac{\Delta u_{\mathrm{srp}}}{an^2},\quad
\Delta u_{\mathrm{srp}} \triangleq u_{\mathrm{srp},s} - u_{\mathrm{srp},t}.
\label{eq:nsroe_m2o}
\end{equation}
Note that this differencing neglects terms of order $\Gamma_t\,\delta\bm{\alpha}$. These terms stem from evaluating the correction of the servicer at $L_t$ and $a_t$ instead of $L_s$ and $a_s$, including the shift of its shadow entry and exit by about $\delta L/n$. Equation~\eqref{eq:nsroe_m2o} therefore holds for $|\delta\bm{\alpha}| \ll |\Delta u_{\mathrm{srp}}|/u_{\mathrm{srp},t}$. For the formation of Sec.~\ref{sec:validation} ($\delta L \approx 2.4\times10^{-4}$), these terms remain below 0.05~m, and the shadow passages of the two spacecraft are shifted by about 3~s. Similarly, the mean NSROE rates follow from Eq.~\eqref{eq:meanrates_shadow} with $C\to\Delta C\triangleq\Delta u_{\mathrm{srp}}/(an)$, to which the Keplerian drift $n_s-n_t = -\tfrac{3}{2}n\,\delta a$ is added:
\begin{equation}
\begin{aligned}
\delta\dot{\bar a} &= 0, &
\delta\dot{\bar L} &= -\tfrac{3}{2}n\,\delta\bar a + \tfrac{2}{\pi}\Delta C\cos\delta_\sun\sin\varepsilon,\\
\delta\dot{\bar h} &= -\tfrac{3}{2}\kappa\,\Delta C\cos\delta_\sun\sin\alpha_\sun, &
\delta\dot{\bar k} &= \tfrac{3}{2}\kappa\,\Delta C\cos\delta_\sun\cos\alpha_\sun,\\
\delta\dot{\bar p} &= -\tfrac{1}{2\pi}\Delta C\sin\delta_\sun\cos\alpha_\sun\sin\varepsilon, &
\delta\dot{\bar q} &= -\tfrac{1}{2\pi}\Delta C\sin\delta_\sun\sin\alpha_\sun\sin\varepsilon.
\end{aligned}
\label{eq:nsroe_mean}
\end{equation}
Outside the eclipse seasons, $\varepsilon = 0$ and $\kappa = 1$, and only the relative eccentricity vector drifts. Since $\delta\bar a$ exhibits no SRP drift, Eq.~\eqref{eq:nsroe_mean} can be integrated exactly over a time step $\Delta t$ during which the Sun direction is held constant. Defining the augmented state $\bm{x} = [a\,\delta\bar{\bm{\alpha}}^T,\ \Delta u_{\mathrm{srp}}]^T$ and letting $\Delta L = n\Delta t$, the mean NSROE are propagated according to
\begin{equation}
\bm{x}(t+\Delta t) =
\begin{bmatrix}
\bm{\Phi}_K & \bm{\phi}_{\mathrm{srp}}\\
\bm{0}^T & 1
\end{bmatrix}
\bm{x}(t),
\qquad
\bm{\phi}_{\mathrm{srp}} = \frac{\Delta L}{n^2}
\begin{bmatrix}
0\\
\tfrac{2}{\pi}\cos\delta_\sun\sin\varepsilon\\
-\tfrac{3}{2}\kappa\cos\delta_\sun\sin\alpha_\sun\\
\tfrac{3}{2}\kappa\cos\delta_\sun\cos\alpha_\sun\\
-\tfrac{1}{2\pi}\sin\delta_\sun\cos\alpha_\sun\sin\varepsilon\\
-\tfrac{1}{2\pi}\sin\delta_\sun\sin\alpha_\sun\sin\varepsilon
\end{bmatrix},
\label{eq:stm}
\end{equation}
where $\bm{\Phi}_K$ is the Keplerian STM of the NSROE. It equals the identity matrix except for the entry $-\tfrac{3}{2}\Delta L$ that couples $a\,\delta\bar a$ into $a\,\delta\bar L$ \cite{koenig2017New}.

Notably, Eqs.~\eqref{eq:nsroe_m2o}--\eqref{eq:stm} depend on the SRP properties only through $\Delta u_{\mathrm{srp}}$, which a relative navigation filter can estimate as a state from relative measurements. Consequently, the absolute accelerations $u_{\mathrm{srp},s}$ and $u_{\mathrm{srp},t}$ are not required. This is a key advantage, as these accelerations depend on the poorly known area-to-mass ratios and optical properties of each spacecraft. Additionally, the shadow enters the model only through $\varepsilon(\delta_\sun)$, rendering an eclipse flag unnecessary. Note that the mean rates already include the shadow, averaged over the revolution. They therefore apply at every time step, in sunlight and in the shadow, and switching them off in the shadow would reduce the drift twice.

\section{Numerical Validation}
\label{sec:validation}

To validate the proposed model, a target and a servicer in GEO ($a = 42{,}164$~km, $e = 10^{-5}$, $i = 3\times10^{-4}$~deg) are propagated numerically for 50 days starting from 24 February 2026. The propagation thus covers the spring eclipse season (26 February to 12 April). The propagator integrates both absolute orbits considering a point-mass Earth and cannon-ball SRP \cite{montenbruck2000Satellite} with a cylindrical shadow for each spacecraft, where the Sun position is obtained from the low-precision analytical ephemeris of Ref.~\cite{montenbruck2000Satellite}. The equations of motion are integrated by a Runge--Kutta (4,5) scheme (MATLAB \texttt{ode45}) with a relative tolerance of $10^{-12}$. Relaxing or tightening this tolerance by one order of magnitude changes the NSROE by less than 0.01~m, except for 0.3~m in $a\,\delta L$. The states are stored every 60~s. The target has $m = 3000$~kg, $A = 100$~m$^2$, and $C_R = 1.5$, while the servicer has $m = 1000$~kg, $A = 15$~m$^2$, and $C_R = 1.5$, such that the target has the larger area-to-mass ratio. With $P_\sun = 4.56\times10^{-6}$~N/m$^2$, the differential SRP acceleration is $\Delta u_{\mathrm{srp}} = -1.254\times10^{-7}$~m/s$^2$ at 1 AU (between 0.994 and 1.022 times this value at the actual Sun distance), and $a\,\Delta\Gamma = -23.6$~m. The initial mean dimensional NSROE are set to $a\,\delta\bar{\bm{\alpha}} = [0,\ 10{,}000,\ 408,\ 289,\ 204,\ 145]^T$~m and mapped to osculating elements using Eq.~\eqref{eq:nsroe_m2o}.

The osculating NSROE obtained from the propagator are mapped to mean NSROE using the inverse of Eq.~\eqref{eq:nsroe_m2o}, both with and without shadow. In parallel, the mean NSROE are propagated by the STM of Eq.~\eqref{eq:stm} from the same initial mean state, where $\varepsilon$ is computed from Eq.~\eqref{eq:epsilon} for the model with shadow, while it is set to zero for the model without shadow. For a fair comparison, both models use $\Delta u_{\mathrm{srp}}$ at the Sun distance of each epoch, held constant over each 60~s step. Both are evaluated against a ground-truth mean, defined as the running mean of the osculating NSROE over one synodic period, $2\pi/(n-\dot\alpha_\sun) \approx 1$~day. It is important to note that the term ``ground-truth mean'' does not denote an exact mean state, which is not uniquely defined, but the reference against which both models are benchmarked, obtained from the numerical propagation independently of the proposed model. This window is chosen since the dominant short-period terms of Eq.~\eqref{eq:u1} and the shadow are periodic in $\psi$, and the running mean therefore removes them. However, the running mean also distorts any curved trajectory. Indeed, the mean relative eccentricity vector turns with the Sun direction and therefore describes a circle of radius $3\pi\,|a\Delta\Gamma|/(\dot\alpha_\sun T) \approx 13$~km, where $T$ is the length of the window. Averaging a vector that turns at the rate $\dot\alpha_\sun$ over $T$ shortens it by the factor $\sin(\dot\alpha_\sun T/2)/(\dot\alpha_\sun T/2)$, which biases the running mean toward the center of this circle by about $13~\mathrm{km}\times(\dot\alpha_\sun T)^2/24 \approx 0.2$~m. Since a second application of the running mean introduces the same bias to second order, this bias is estimated as the difference between the running mean applied twice and once, and is subtracted from the latter. This estimate (up to 0.2~m in the relative eccentricity vector and 0.36~m in $a\,\delta L$) does not rely on the proposed model. It is, however, less accurate at the start and end of the eclipse season, where the shadow arc appears and vanishes abruptly. The ground-truth mean is undefined during the first and last day of the propagation.

\begin{figure}[hbt!]
\centering
\includegraphics[width=0.68\textwidth]{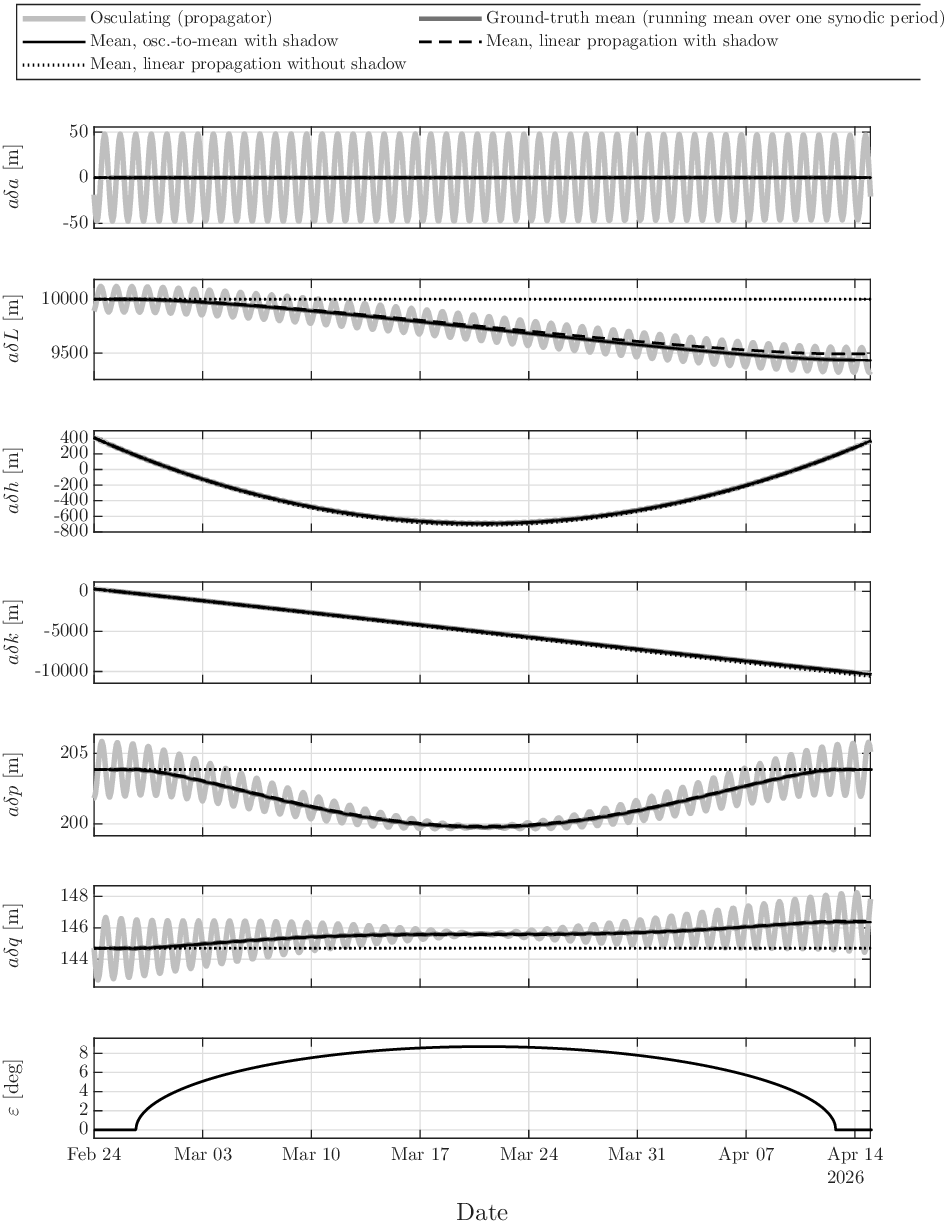}
\caption{Osculating, ground-truth mean, and mean dimensional NSROE over the spring eclipse season; bottom: half-angle of the shadow arc.}
\label{fig:season}
\end{figure}

\begin{figure}[hbt!]
\centering
\includegraphics[width=0.68\textwidth]{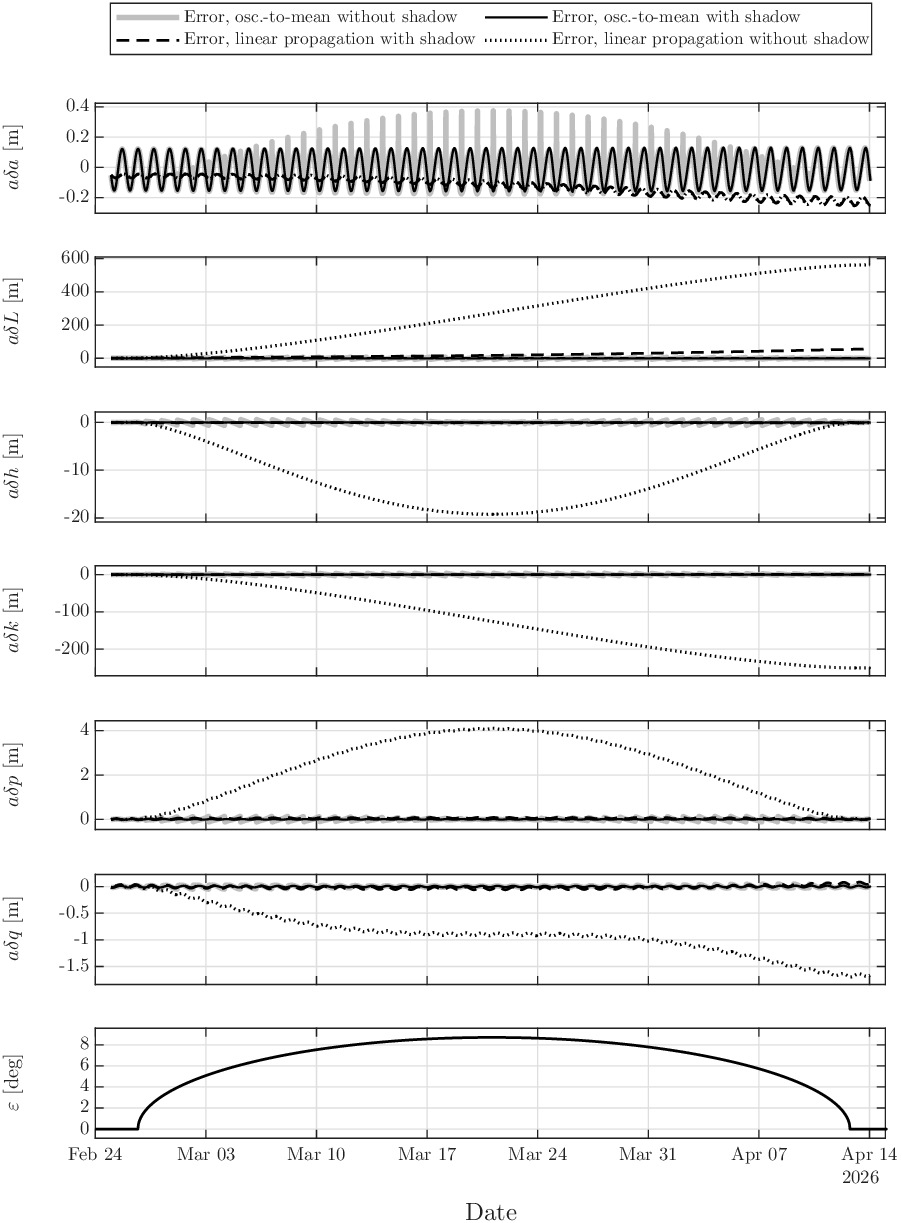}
\caption{Error of the mean NSROE with respect to the ground-truth mean over the spring eclipse season, for the osculating-to-mean transformation and the STM propagation, with and without shadow.}
\label{fig:season_res}
\end{figure}

The NSROE over the eclipse season are depicted in Fig.~\ref{fig:season}, together with the ground-truth mean. The relative eccentricity vector drifts by about $3\pi\,|a\Delta\Gamma| = 222$~m per day in the direction perpendicular to the Sun direction. Meanwhile, the osculating elements oscillate about the mean ones with the amplitudes given by Eq.~\eqref{eq:u1}, reaching up to $5\,|a\Delta\Gamma| \approx 118$~m in $a\,\delta L$. The errors of the mean NSROE with respect to the ground-truth mean are depicted in Fig.~\ref{fig:season_res}. When the shadow is accounted for, the error of the osculating-to-mean transformation remains below 0.16~m in $a\,\delta a$, 0.19~m in the relative eccentricity vector, 0.64~m in $a\,\delta L$, and 0.02~m in the relative inclination vector. Without the shadow, this error reaches 6.9~m in $a\,\delta L$ and 3.5~m in $a\,\delta k$, since the correction is wrong during each shadow passage. The STM propagation with shadow follows the ground-truth mean to within 0.5~m in the relative eccentricity and inclination vectors over the whole season. Its error in $a\,\delta L$, however, grows to 57~m, since the Keplerian drift $-\tfrac{3}{2}n\,\delta a$ accumulates any error in the mean $a\,\delta a$, which the STM keeps constant. Part of this error (about 24~m) stems from the initial error of the transformation in $a\,\delta a$ (0.05~m). The remainder stems from the drift of $a$ of order $e$ discussed in Sec.~\ref{sec:shadow}. Indeed, the eccentricity of the target, which is not controlled in this simulation, grows from $10^{-5}$ to $4.6\times10^{-4}$ perpendicular to the Sun direction. The drift of $a\,\delta a$ predicted from the work of SRP over the sunlit arcs of both spacecraft (0.155~m over the season) matches that of the ground-truth mean (0.20~m) to within 0.05~m. Accordingly, when restarted from the ground-truth mean, the STM propagation accumulates an error of 33~m in $a\,\delta L$, close to the 29~m predicted from this drift. Conversely, when the shadow is omitted, the errors of the STM propagation reach 251~m in $a\,\delta k$ and 564~m in $a\,\delta L$. These errors correspond to the accumulated drifts of Eq.~\eqref{eq:meanrates_shadow} that the model without shadow neglects.

\begin{figure}[hbt!]
\centering
\includegraphics[width=0.68\textwidth]{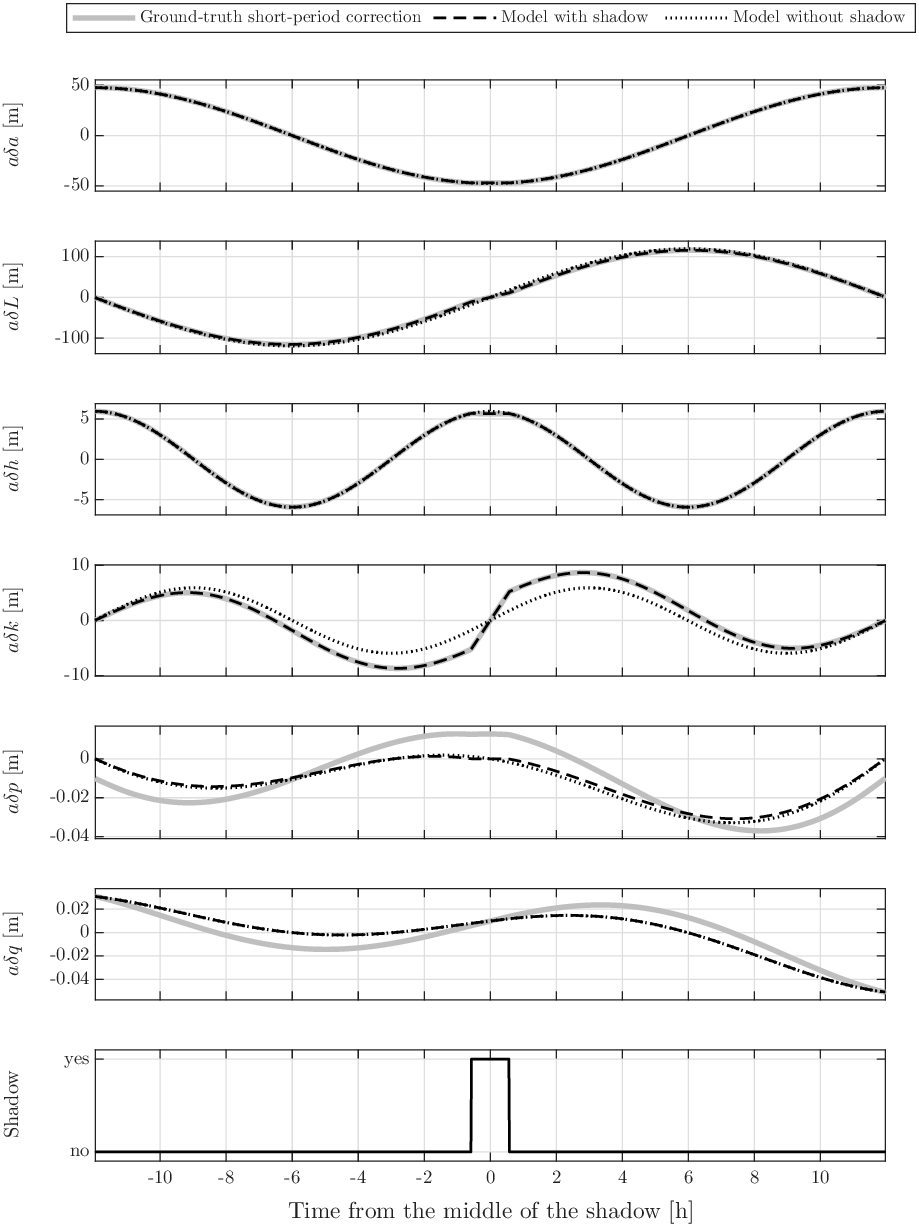}
\caption{Short-period correction over the revolution of the longest shadow: ground truth and model with and without shadow.}
\label{fig:rev_sp}
\end{figure}

\begin{figure}[hbt!]
\centering
\includegraphics[width=0.68\textwidth]{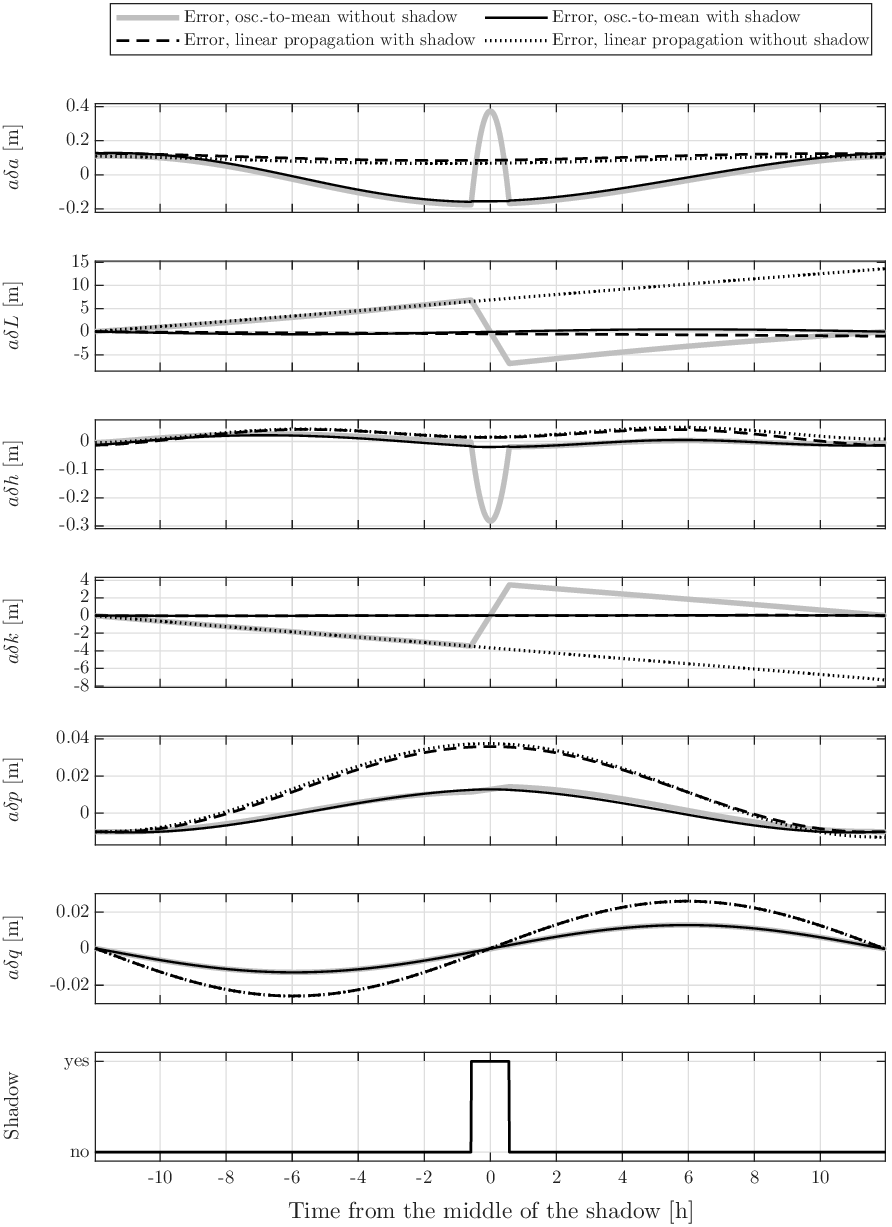}
\caption{Error of the mean NSROE with respect to the ground-truth mean over the revolution of the longest shadow, for the osculating-to-mean transformation and the STM propagation, with and without shadow.}
\label{fig:rev_res}
\end{figure}

To further examine the behavior of the model during a shadow passage, Figs.~\ref{fig:rev_sp} and \ref{fig:rev_res} zoom on the revolution with the longest shadow (69~min, centered on 21 March 2026). Specifically, Fig.~\ref{fig:rev_sp} compares the short-period correction of the model with the ground-truth short-period correction, namely the osculating NSROE minus the ground-truth mean. The model with shadow follows the ground truth through the shadow (where the osculating elements freeze) with an error that remains below 0.54~m. In contrast, the model without shadow keeps rotating with $L$, yielding errors of up to 6.9~m in $a\,\delta L$ and 3.5~m in $a\,\delta k$. As a result, the mean NSROE obtained without shadow jump during the shadow (Fig.~\ref{fig:rev_res}), while those obtained with shadow remain within 0.54~m of the ground-truth mean. Over the same revolution, the STM propagation started from the transformed mean state follows the ground-truth mean to within 0.95~m with shadow (mainly in $a\,\delta L$, due to the initial error in $a\,\delta a$), while its error without shadow grows to 14~m in $a\,\delta L$ and 7.3~m in $a\,\delta k$.

\section{Conclusions}
\label{sec:conclusions}

This Note presents the mean dynamics and the mean--osculating transformation of the nonsingular relative orbital elements of a close formation in a near-circular, near-equatorial orbit under solar radiation pressure, accounting for the Earth shadow. To first order in solar radiation pressure, the mean relative elements drift only in the relative eccentricity vector outside the eclipse seasons. During the eclipse seasons, the Earth shadow reduces this drift and introduces additional drifts of the relative mean longitude and of the relative inclination vector. All these drifts are functions of the half-angle of the shadow arc, which follows from the Sun declination.

The resulting state transition matrix (augmented with the differential SRP acceleration) and the continuous, piecewise mean--osculating transformation depend on the SRP properties only through this differential acceleration, which a relative navigation filter can estimate. Over a full GEO eclipse season, the transformation recovers the ground-truth mean to within 0.7~m, and the transition matrix propagates the mean relative eccentricity and inclination vectors to within 0.5~m of it. The error in the relative mean longitude, however, grows to 57~m over the season (about 1.2~m per day on average), since the Keplerian drift accumulates small errors in the mean relative semimajor axis. Omitting the shadow leads to errors of hundreds of meters, along with jumps at each shadow passage.

The proposed model is therefore suited as the SRP component of the relative dynamics model used for the guidance and navigation of GEO servicers, provided that the mean relative state is periodically re-estimated by the navigation filter. The solar radiation pressure acting on attitude-dependent surfaces and the coupling with the lunar and solar gravity are beyond the scope of this Note and are left for future work.

\section*{Appendix: Constants of the Short-Period Correction with Shadow}

The constants of Eqs.~\eqref{eq:s}--\eqref{eq:ell} ensure that $\bm{u}_1$ has a zero average and are given as follows:
\begin{align*}
\beta &= \frac{\chi}{\pi}\,(\sin\varepsilon-\varepsilon\cos\varepsilon), \qquad
c_\ell = -\frac{\chi\,\varepsilon}{\pi}\,\big[\sin\varepsilon+(\pi-\varepsilon)\cos\varepsilon\big],\\
c_a &= \frac{2a\Gamma\cos\delta_\sun}{\pi}\,(\sin\varepsilon-\varepsilon\cos\varepsilon), \qquad
c_L = 2\Gamma\cos\delta_\sun\sin\varepsilon\left(1-\frac{\varepsilon}{\pi}\right),\\
c_h &= \Gamma\cos\delta_\sun\left[-\frac{\cos\alpha_\sun\sin 2\varepsilon}{8\pi}+\frac{\varepsilon\cos(\alpha_\sun-2\varepsilon)}{4\pi}-\frac{\sin\alpha_\sun\sin 2\varepsilon}{4}+\frac{3\varepsilon}{2}\left(1-\frac{\varepsilon}{\pi}\right)\sin\alpha_\sun\right],\\
c_k &= \Gamma\cos\delta_\sun\left[-\frac{\sin\alpha_\sun\sin 2\varepsilon}{8\pi}+\frac{\varepsilon\sin(\alpha_\sun-2\varepsilon)}{4\pi}+\frac{\cos\alpha_\sun\sin 2\varepsilon}{4}-\frac{3\varepsilon}{2}\left(1-\frac{\varepsilon}{\pi}\right)\cos\alpha_\sun\right],\\
c_p &= \Gamma\sin\delta_\sun\left[\frac{\sin\alpha_\sun\sin\varepsilon}{2\pi}-\frac{\varepsilon\sin(\alpha_\sun-\varepsilon)}{2\pi}-\frac{\cos\alpha_\sun\sin\varepsilon}{2}\right],\\
c_q &= \Gamma\sin\delta_\sun\left[-\frac{\cos\alpha_\sun\sin\varepsilon}{2\pi}+\frac{\varepsilon\cos(\alpha_\sun-\varepsilon)}{2\pi}-\frac{\sin\alpha_\sun\sin\varepsilon}{2}\right],
\end{align*}
where $\bm{c} = [c_a,\ c_L,\ c_h,\ c_k,\ c_p,\ c_q]^T$. Note that all these constants vanish in the absence of shadow, and that $\beta$ is the mean rate of $-\ell$ caused by the constant $c_a$.

\section*{Acknowledgments}

\textbf{Declaration of Generative AI and AI-Assisted Technologies:} During the preparation of this manuscript, the author used Claude Opus 5.5 by Anthropic to condense the author's technical note into the manuscript text and improve its language clarity and structural flow. Following the use of this tool, the author reviewed, edited, and verified all text, and takes full responsibility for the technical accuracy and integrity of the final content.

\bibliography{references}

\end{document}